# Strengthened Warm Conveyor Belts Amplify Upper-level Rossby Wave Extremes in a Warming Climate

**Authors:**

Zhaoyu Liu,[1]* Lei Wang,[1]* Tiffany A. Shaw[2]

**Affiliations:**

[1]Department of Earth, Atmospheric and Planetary Sciences, Purdue University; West Lafayette, Indiana 47907, USA.

[2]Department of the Geophysical Sciences, University of Chicago; Chicago, Illinois 60637, USA.

*Corresponding authors. Email: liu3315@purdue.edu; leiwang@purdue.edu

**Abstract:**

Warm Conveyor Belts (WCBs) are coherent warm and moist air streams embedded within traveling midlatitude storms. They transport large amounts of heat and moisture poleward and upward, producing clouds and heavy precipitation while modifying the upper-level atmospheric circulation. However, how WCBs shape Rossby waves and how their influence changes in a warming climate remain unclear. Here, by linking WCBs to upper-level Rossby wave events globally, we show that their influence is strongly nonlinear across the wave amplitude distribution. WCBs have little effect on weak-to-moderate waves but emerge as a key driver for the most extreme waves (e.g. $>99^{th}$ percentile), contributing approximately 30% of their peak amplitude on average. This preferential amplification helps explain the stronger response of extreme upper-level waves to global warming in CMIP6 model projections. In winter, $99^{th}$-percentile wave activity increases by up to 10 $m\ s^{-1}\ K^{-1}$, compared with up to 2 $m\ s^{-1}\ K^{-1}$ for mean wave activity. Averaged across the extratropics, the extreme response exceeds four times the mean response.

# INTRODUCTION

Warm conveyor belts (WCBs) are coherent, warm, and moist airstreams associated with traveling midlatitude storms (*1*, *2*). They typically originate near the surface within a storm’s warm sector and rapidly ascend to the upper troposphere within a day or two in their divergent outflows. During their transient ascent, WCBs transport a large amount of heat and moisture poleward and upward, often forming an elongated cloud band (*3–5*) and producing widespread intense precipitation, that can lead to high-impact weather extremes.

Beyond their contribution to surface storms and precipitation (*6–10*), WCBs can also modify large-scale circulation in the upper troposphere including jet streams and their north-south meanderings known as Rossby waves, which together shape the midlatitude weather systems (*11–15*). Through their slantwise poleward and upward motion, WCBs transport low-potential-vorticity (PV) air from the subtropical near surface into the midlatitude tropopause, promoting the formation and amplification of upper-level anticyclonic ridges (*15–20*). In addition, ascending air parcels within WCBs often experience strong diabatic heating, primarily driven by condensation and latent heat release. This diabatic heating can generate substantial negative PV anomalies aloft, further enhancing the waviness of upper-level flows (*12*, *19*, *20*). These WCB-driven diabatic processes have been proposed as important pathways that can lead to high-impact persistent circulation anomalies, such as atmospheric blocking (*21–25*), Rossby wave packet (*26*) and Rossby wave breaking (*27–29*), which together may trigger compound weather extremes (*30*, *31*). WCBs also represent a major source of uncertainty limiting the predictability of midlatitude weather systems (*32–35*).

Under global warming, WCBs are generally projected to strengthen, accompanied by enhanced latent heat release and stronger diabatic PV generation (*36*). Such strengthening has often been proposed to explain the intensification of extratropical cyclones as climate warms, especially for the most intense cyclones (*9*, *10*). However, despite these well-studied impacts on surface weather, to what extent WCBs can shape future upper-tropospheric circulations, particularly the future response of upper-level high-impact Rossby waves, remains poorly understood. This knowledge gap arises partly because evidence for WCB-driven Rossby wave modification has largely been limited to individual case studies (*12*, *19*), unlike the systematically examined relationship between WCBs and extratropical cyclones (*8*, *9*, *19*). In addition, although the moisture related diabatic effects on Rossby waves have been frequently discussed, previous works have mostly examined the broader nonconservative effects, which estimate diabatic heating by either using budget residual (*37*, *38*), PV decomposition (*26*, *39*) or parameterized diabatic heating rate (*40*), rather than explicitly deriving the contributions from WCB trajectories. Therefore, a systematic and quantitative investigation connecting WCB-specific forcing to the full spectrum of upper-level wave events is still lacking, limiting our ability to generalize this dynamical linkage and assess its climate impacts on future circulation changes. Bridging this weather-climate schism (*41*) is critical because long-term changes in climate-scale Rossby wave statistics ultimately emerge from the accumulated response of individual weather systems and their underlying dynamical processes.

On the other hand, the future response of midlatitude waviness has been intensively studied over the past decades. However, most explanations have focused on the mean circulation responses and changes in the mean atmospheric state. Little is known about how those local and extreme Rossby wave events respond to warming and what specific weather-scale process is underlying their changes. Climate models generally project a weakening of mid-level waviness (~500hPa) under climate change (*42–44*), associated with projected decreases in 500hPa blocking frequency (*45*, *46*) and near-surface temperature variability (*47*). A robust declining trend has not clearly emerged during the satellite era, with conclusions remaining sensitive to the choice of waviness metrics (*48*), as well as internal variability of the climate system (*49*). The projected response of mid-level waviness has often been attributed to the reduced equator-to-pole temperature gradient driven by Arctic amplification (*50*). Meanwhile, other factors such as land-sea thermal contrast (*51*) and a rising tropopause height (*52*) can also modify the amplitude and scale of midlatitude waves.

More recently, studies have revealed a significant increase in upper-level (~250hPa, jet stream level) waviness associated with its extremes under global warming, manifested as a “fast gets faster” response in meridional jet stream winds (*53*, *54*). This finding extends our understanding beyond changes in the mean state toward local and extreme circulation responses. The “fast gets faster” response is further explained by the “moist gets moister” mechanism whereby warmer air holds more moisture following the Clausius-Clapeyron relation, increasing the density contrast between high- and low- pressure systems and thereby strengthening jet stream winds through the moist thermal wind balance (*53–55*).

Nevertheless, despite these advances, the weather-climate schism regarding midlatitude waviness change still exists, leaving an open question as to how changes in the climate-scale Rossby wave statistics can be predicted from the accumulated response of individual weather systems. Here, we bridge this gap by first establishing a robust relationship between WCBs and upper-level wave amplification through counterfactual WCB-removal experiments based on all identified upper-level wave events in the ERA5 reanalysis. We then use this relationship to predict the future responses of upper-level waviness based on changes in WCBs under global warming and test these predictions against CMIP6 model projections.

# RESULTS

## Warm conveyor belt is crucial in amplifying extreme upper-level waves

We first track WCB trajectories and identify upper-level Rossby wave events using ERA5 reanalysis dataset (see Method). Figure 1 shows two examples of extreme upper-level wave events and their associated upstream WCBs. The Northern Hemisphere case is characterized by a prominent anticyclonic ridge accompanied by a cyclonic wave-breaking structure over the North Atlantic. This extreme weather system subsequently produced intense precipitation and eventually caused widespread flooding events across Europe (*27*, *30*). The Southern Hemisphere case features a strong cyclonic trough over the South Pacific, associated with a persistent blocking event lasting more than five days. In both cases, strong upstream WCB activity is observed, with ascending airstreams extending across a large portion of the wave structures and exerting a substantial influence on their formation and amplification.

After identifying all upper-level wave events and their associated WCB trajectories, we find that their joint distribution reveals a pronounced positive skew toward both larger-amplitude waves and stronger WCB activity (Fig. 1c), with a Spearman correlation of 0.76. While most weak-to-moderate wave events exhibit little or no association with WCB activity, the strongest wave events are often accompanied by intense WCBs, revealing a close coupling between large-amplitude waves and WCB activity. This positive correlation highlights the increasing impact of WCBs on the upper tail of the Rossby wave distribution, suggesting that WCBs and their diabatic processes become increasingly dominant in shaping extreme waves relative to moderate-amplitude waves. Notably, the relationship between Rossby waves and WCBs is not simply linear but highly nonlinear, following an approximately exponential form (Fig. S1), thereby underscoring the disproportionate contribution of WCBs to the Rossby wave distribution.

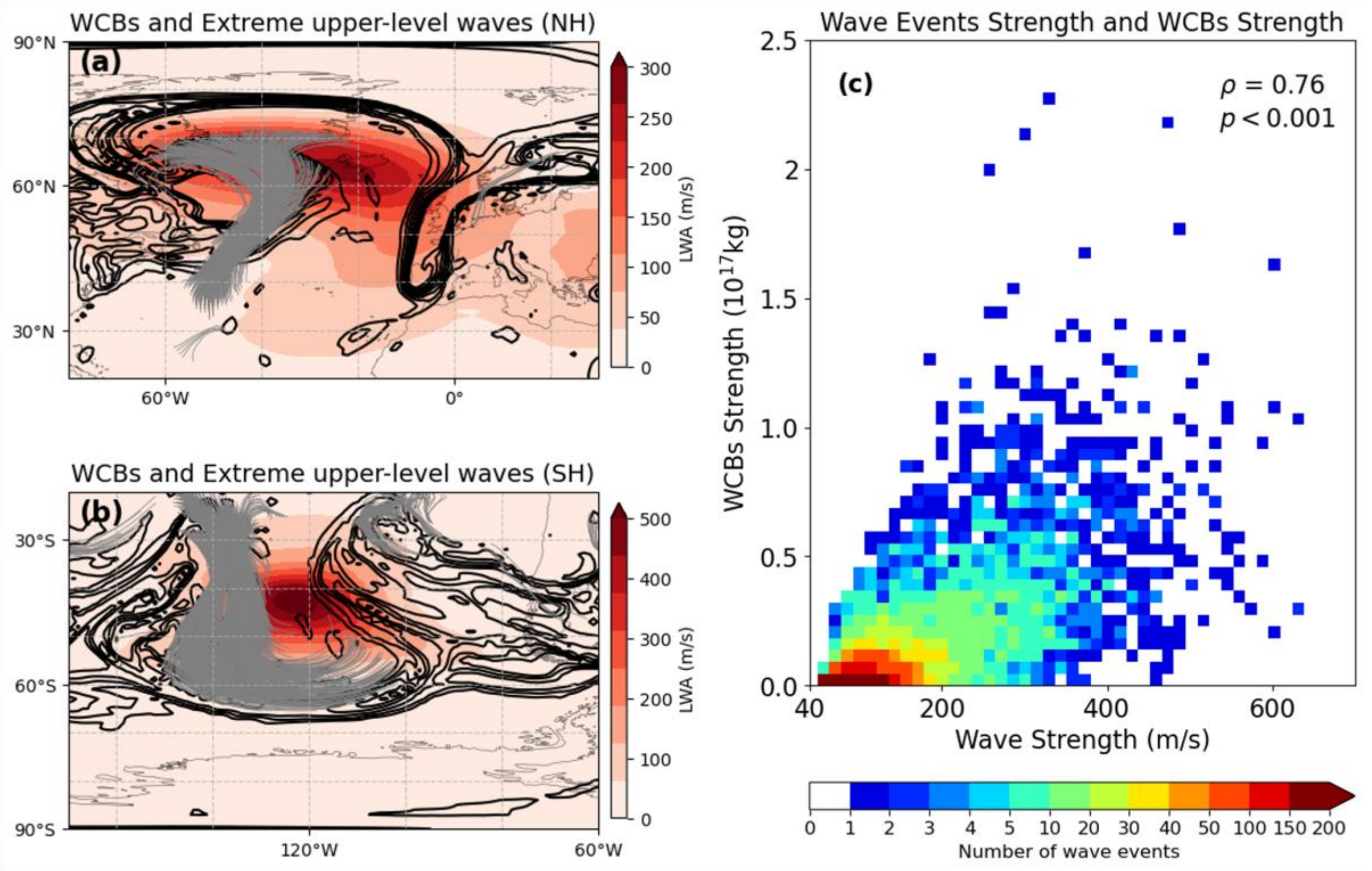

**Fig. 1. Relationship between upper-level wave events and upstream warm conveyor belt strength.** (a) Example of an extreme Northern Hemisphere (NH) upper-level wave event and its associated upstream WCBs on Sep $22^{nd}$, 1993. Contours show potential vorticity on the 325K isentropic level, and shading indicates the corresponding local wave activity (LWA) that measures the amplitude of this event. Grey trajectories denote WCB airstreams that are released 48 hours before the wave peak date. (b) As in (a), but for an extreme Southern Hemisphere (SH) wave event on Aug $9^{th}$, 1986. (c) Two-dimensional histogram between all upper-level (325K) Rossby wave events and the associated WCB strength in winter seasons of both hemispheres (DJF for NH, JJA for SH), expressed by the mass of WCB trajectories that enter the upper-level waves within the 48-hour interval. Colors indicate the number of Rossby wave events in each bin. The Spearman coefficient $\rho$ and corresponding $p$ value are shown in the upper-right corner.

To quantify the role of WCBs across the full distribution of upper-level waves and to establish a causal relationship between WCBs and wave amplification, we build a simple PV model to perform targeted perturbation experiments, in which each wave event is reconstructed both with (control experiment) and without WCB forcing (counterfactual WCB-removal experiment; see Method). The control experiment aims to reproduce the observed wave lifecycle (see the validation in Fig. S2), while the WCB-removal experiment is designed to provide a hypothetical evolution of the observed wave event in the absence of WCBs. Differences between the two reconstructions therefore provide a direct estimate of the contribution of WCBs to wave amplification.

Figure 2a-d compares the reconstructed PV structures and corresponding LWA for moderate (~$50^{th}$ percentile) and extreme ($>99^{th}$ percentile) upper-level wave events with and without WCB forcing. Moderate wave events are largely insensitive to this hypothetical WCB removal, with wave amplitudes and PV structures remaining nearly unchanged (Fig 2c, d). This weak sensitivity suggests that WCB-associated diabatic processes are not actively involved in the development of most weak-to-moderate-amplitude waves, whose evolution is instead primarily governed by dry Rossby wave dynamics such as the $\beta$ effect, baroclinic conversion and downstream development. To test this hypothesis, we also perform a complementary experiment in which the eddy PV advection term (which absorbs these dry processes) is removed while WCB related diabatic forcing is retained. As shown in Fig S3, nearly all moderate wave events disappear, confirming that dry dynamics dominate the development of these weaker events.

In contrast, extreme wave events are strongly suppressed when WCB forcing is removed (Figure 2a, b). Without WCB-associated diabatic PV generation and transport, the maximum LWA of these extreme waves is reduced by approximately 30% on average. For some extreme cases, the WCBs even contribute more than 50% of the wave amplitude, becoming the dominant driver of wave amplification. These results suggest that many observed upper-level waves would fail to amplify into extreme events in the absence of WCB forcing, demonstrating that WCB-associated diabatic processes are essential for generating the most extreme upper-level waves. Figure S4 illustrates this mechanism using a well-documented extreme wave event that peaked on $22^{nd}$ September 1993 and subsequently caused severe flooding over western Europe (*27*, *30*). The event started with a small-amplitude ridge over the western Atlantic three days earlier and underwent rapid amplification as it propagated downstream. It reached a maximum LWA exceeding 300 m $s^{-1}$ on the peak date and was associated with intense upstream WCB activity along its path. In the control reconstruction, the model successfully reproduces this evolution and the large LWA amplitude. However, in the WCB-removal experiment, the ridge continues to propagate eastward, but fails to undergo substantial amplification, with its maximum LWA reduced by more than 50% on the same peak date. This case study demonstrates that WCB-induced diabatic forcing is essential to the amplification of this extreme upper-level wave, which would otherwise fail to reach extreme amplitudes in the absence of WCB forcing.

Figure 2e extends this analysis across the full spectrum of upper-level wave events. The contribution of WCBs to wave activity growth is overall negligible for weak and moderate waves below the $70^{th}$ percentile, but increases rapidly toward the upper tail of the distribution. This strongly nonlinear relationship highlights the disproportionate impact of WCBs on upper-level wave amplification: WCBs exert little influence on most low-amplitude wave events, yet become increasingly essential as wave amplitude increases. For some extreme events, WCB forcing even becomes the dominant contributor to wave growth. In contrast, the contribution of eddy PV advection, which absorbs the dry processes, remains comparatively uniform across the wave distribution and primarily dominates the weak to moderate wave regimes (Fig. S5).

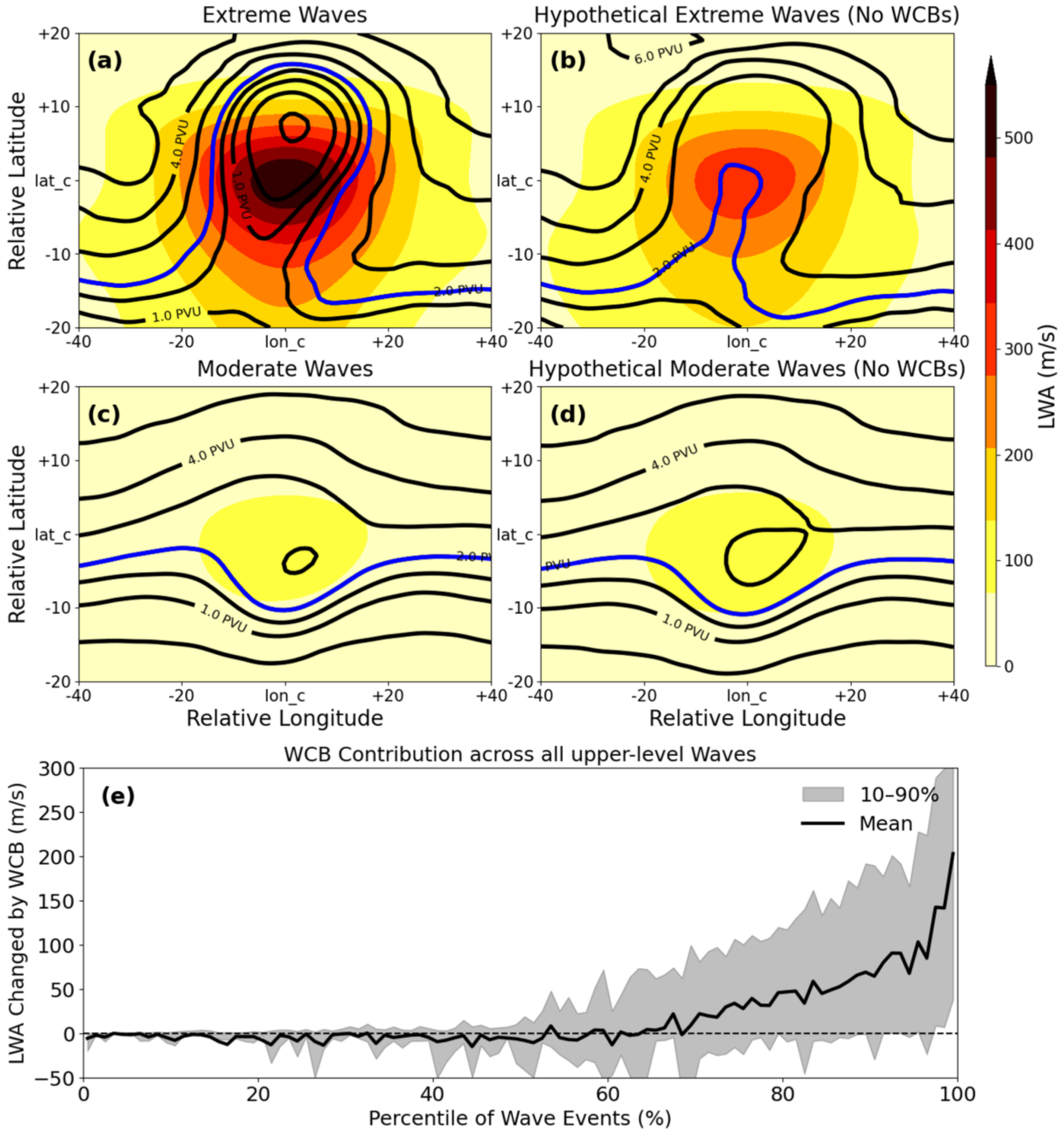

**Fig. 2. Reconstruction of upper-level wave events with and without warm conveyor belt (WCB) forcing.** Reconstruction of (a,b) extreme ($>99^{th}$) and (c,d) moderate ($\sim 50^{th}$) upper-level wave events on the 325-K isentropic surface during Northern Hemisphere extended winter (NDJFM). Panels (a,c) show the composite potential vorticity (PV; contours) and corresponding local wave activity (LWA; shading) on the peaking dates of upper-level wave events, reconstructed with the full PV forcings (control experiment). Panels (b,d) show the corresponding reconstruction with WCB induced PV forcings being removed (counterfactual WCB-removal experiment). The marked blue contour indicates the 2PVU dynamical tropopause. (e) Difference in the peak LWA across all upper-level wave events with and without WCB forcings (control – WCB-removal), shown as a function of event percentile from 1 to 99. The gray shading indicates the $10^{th}$–$90^{th}$ percentile range of the LWA difference, and the black curve shows the mean LWA difference.

Our systematic analysis across all individual wave events demonstrates that WCB-induced wave amplification is a common mechanism for most extreme upper-level waves, rather than being limited to individual cases. We can now rely on this weather-scale mechanism to predict how changes in WCBs may influence future Rossby wave statistics under global warming. Because WCBs preferentially amplify extreme wave events, accounting for 30% of their peak amplitude on average, while exerting limited influence on weak to moderate waves, changes in WCB activity under warming are therefore expected to preferentially affect the tail of Rossby wave distribution rather than shifting the entire distribution uniformly. If the counterfactual WCB-removal experiment is regarded as a baseline state, and the full-forcing control experiment represents a state influenced by strengthened WCBs and diabatic activity, then the difference in LWA between these two states (Fig. 2e) provides the expected response pattern across upper-level waves as climate warms. This theoretical response predicts a strongly nonlinear structure, in which the most extreme waves will amplify much more rapidly than the mean. By contrast, the influence of dry dynamics tends to be more uniform across the Rossby wave distribution (Fig. S5). Changes in dry processes, which are related to changes in the large-scale background state such as jet streams, PV, or temperature gradients, may affect wave events more evenly across their distribution and therefore primarily account for changes in mean waviness under global warming, consistent with previous studies establishing the connection between Arctic amplification and mean circulation response. Our findings therefore suggest that, while changes in the mean background state or dry dynamical processes are already able to explain the first order changes in the mean circulation, explaining the response of circulation extremes additionally requires consideration of those local weather-scale diabatic processes such as WCBs.

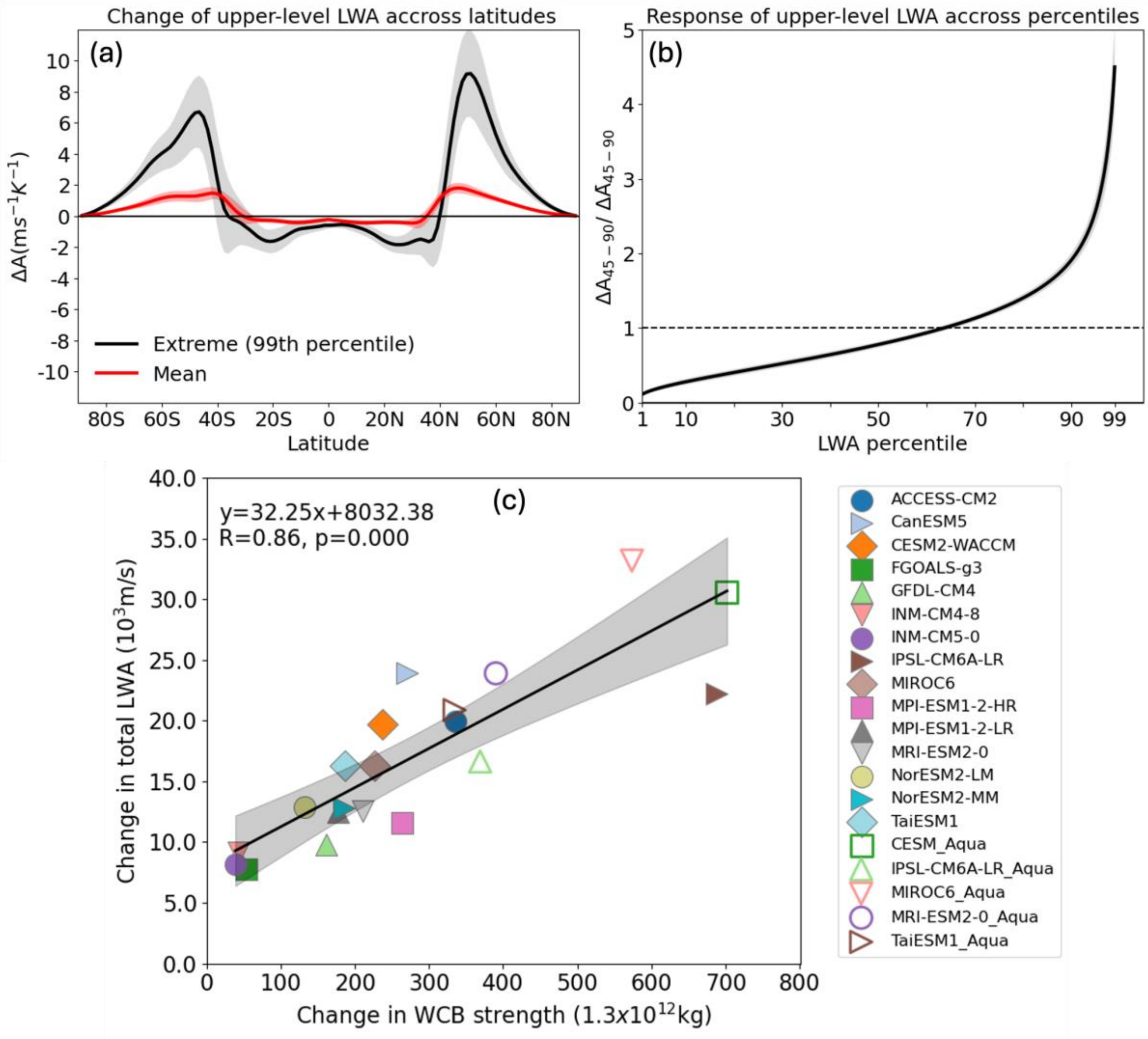

**Fig. 3. Future projections of upper-level Rossby waves and WCBs.** (a) Change of upper-level (325K isentrope) local wave activity (LWA) across latitudes in winter seasons (DJF in NH, while JJA in SH). Red curve indicates changes in mean LWA, while black curve indicates changes in the extreme ($>99^{th}$). (b) Change of extratropical (45°-90°) averaged upper-level local wave activity in both hemispheres across percentiles relative to the response of the mean in winter seasons. (c) Relationship between changes in warm conveyor belt strength and total local wave activity per each extreme ($90^{th}$) upper-level (325K) wave event in both hemisphere across CMIP6 models (listed in the right box). Each marker represents an individual model, with distinct colors and symbols. Solid symbols indicate the atmosphere and ocean coupled models, AOGCMs, while hollowed symbols indicate the Aquaplanent models, Aqua. The black line denotes the best-fit linear regression, with the shaded region indicating the 95% confidence interval of the fit. Notably, the LWA percentile in (a)(b) is based on the aggregation of LWA along all longitudes and days at each latitude, representing the latitude dependent extreme value. While the LWA percentile in (c) is based on the total LWA of all identified individual wave events, representing the event-based extreme value.

## Future changes in extreme upper-level waves

To test our prediction for future Rossby wave changes, we calculate local wave activity (LWA) and track upper-level wave events as well as WCBs in CMIP6 models (see Method), and then analyze their projected responses under global warming. CMIP6 models project that upper-level Rossby waves are, on average, amplified as the climate warms, indicated by an increase in LWA of up to 2 $ms^{-1}/K$ across the extratropics (Fig. 3a, red line). However, we do find this moderate response in mean waviness obscures a much stronger amplification of extreme waves: the $99^{th}$ percentile LWA increases by up to 10 $ms^{-1}/K$, more than four times the rate of increase of the average LWA (Fig. 3a, black line and Fig. 3b), revealing a robust nonlinear response consistent with our prediction. By identifying individual extreme wave events, we find such rapid amplification is also reflected in the deformation of their PV contours, which extend farther poleward and equatorward, indicating enhanced meridional meandering of upper-level flows under warming (Fig. S7a 7b). In contrast, the average change in PV meandering across all wave events is difficult to detect (Fig. S7c). This nonlinear response pattern in upper-level LWA and PV meandering is also consistent with previous studies based on the projection of meridional jet stream winds, which identified the “fast gets faster” response (*53*). Our results confirm that changes in extreme upper-level waves do not simply scale with the mean response. Instead, the tail of the wave activity distribution exhibits a much stronger sensitivity to global warming, consistent with our prediction based on the nonlinear relationship between WCBs and upper-level wave amplification.

For the future response of WCB activity, CMIP6 models project that WCBs will strengthen and become more frequent under global warming (Fig. S9), consistent with previous studies using CESM-LENS (*36*). Individual WCB trajectories are projected to reach higher altitudes (Fig. S10a, b), release more latent heating (Fig. S10c) and generate stronger negative PV anomalies (Fig. S10d), together creating an increasingly favorable condition for the amplification of extreme upper-level waves in the warmer climate.

Combining these projections, we find that the amplification of extreme upper-level waves scales linearly with the increase in WCB strength across CMIP6 models, providing further support for the proposed linkage between WCB activity and Rossby wave amplification. This relationship suggests that projected changes in WCBs can serve as an indicator of the future amplification of extreme upper-level waves. Models projecting larger (smaller) increases in WCB activity consistently exhibit stronger (weaker) amplification of extreme upper-level waves, with the magnitude of the wave response scaling proportionally with WCB changes.

Over the satellite era (1979-2023), although a robust strengthening trend in WCB activity among most of percentile ranges has not clearly emerged, the strengthening trend in WCB activity associated with those extreme Rossby waves starts to be discernible, and appears more pronounced in the Northern Hemisphere than that in the Southern Hemisphere (Fig. 4a, 4b). This strengthening trend suggests that the WCB-driven mechanism for extreme Rossby wave amplification is becoming more prominent in the past ~45 years, highlighting the increasing role of WCBs and related diabatic processes in shaping midlatitude circulation. Consistent with this increasing trend in WCB activity, we also detect a corresponding strengthening trend in extreme upper-level waves, with the clearest signal occurring in the Southern Hemisphere. The relatively weaker trend in the Northern Hemisphere suggests that additional processes, such as Arctic amplification (*53*) and internal climate variability, may also affect upper-level waviness and partially obscure the WCB-related signal. Nevertheless, because the increase in WCB activity appears stronger in the Northern Hemisphere (NH), we could therefore expect that, after Arctic sea ice has largely melted, extreme upper-level waves may amplify faster in the NH than in the SH, consistent with the SSP585 projection, in which the amplification of upper level extreme Rossby waves is stronger in the NH than in the SH (Fig 3; Fig. S7).

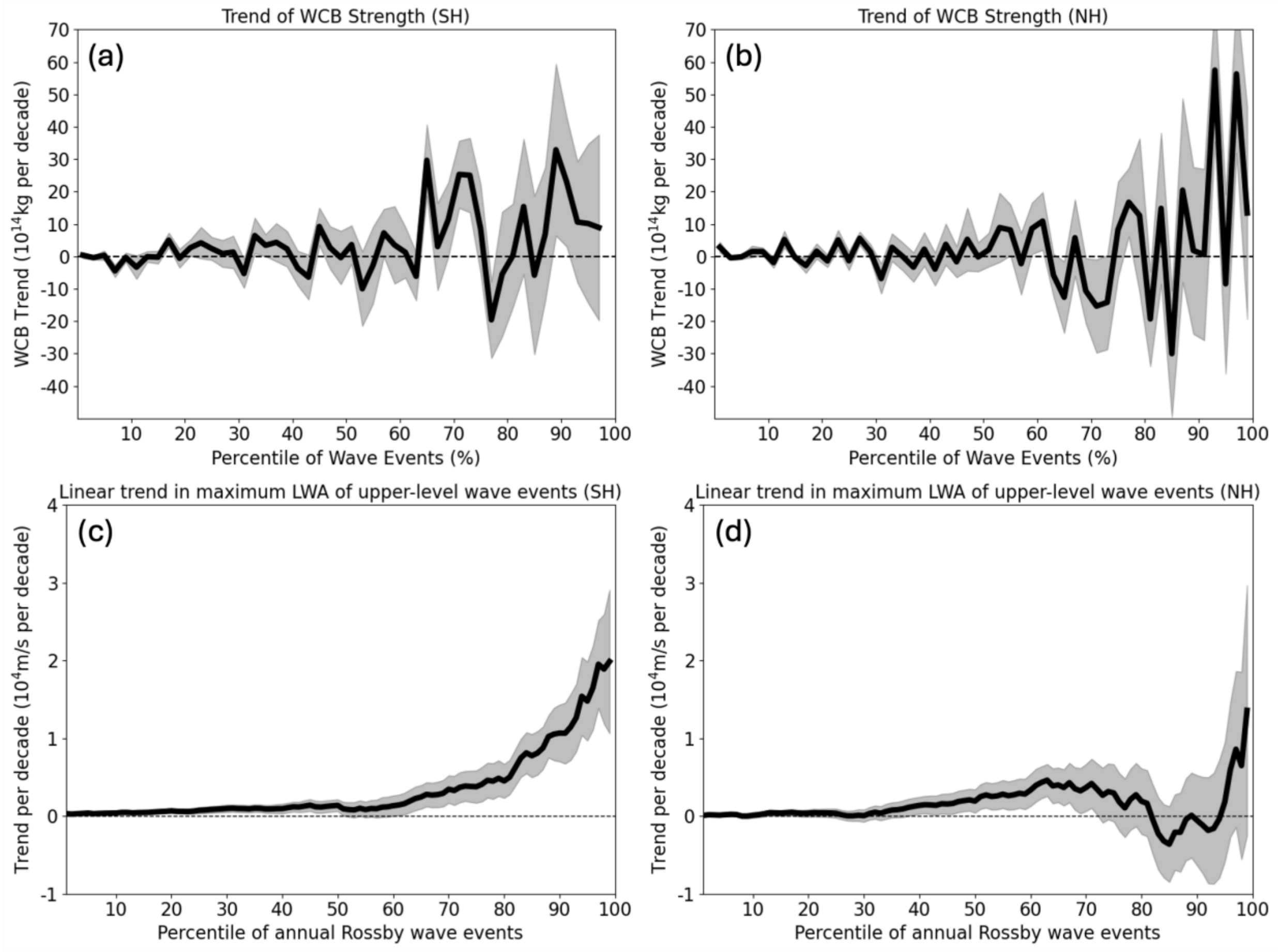

**Fig. 4. Trend in WCB strength and LWA across upper-level wave events.** (a)(b) Linear trends in wintertime WCB strength (kg per decade) of the two hemispheres (DJF in NH and JJA in SH) as a function of upper-level wave intensity, defined by percentiles of total local wave activity (LWA). For each year, all upper-level wave events are ranked according to their total LWA, and WCB strength is averaged within each percentile bin. Linear trends are then calculated for each percentile using 45 years of ERA5 reanalysis from 1979 to 2023. Shading indicates the one standard error interval estimated from a two-sided Student’s $t$ test. Positive values indicate increasing WCB strength over time. (c)(d) Trend in the corresponding total LWA across upper-level wave events.

# DISCUSSION

The present study reveals a robust linkage between warm conveyor belts (WCB) and upper-level Rossby wave amplification, providing a dynamical framework for understanding and predicting future changes in jet stream waviness under global warming. Specifically, we find that WCBs exert only minimal influence on weak to moderate wave events (e.g. $<70^{th}$) but become increasingly important in shaping the most extreme waves (e.g. $>99^{th}$). This nonlinear relationship predicts that extreme Rossby waves respond more vigorously to warming than mean wave activity, because WCB-driven amplification preferentially enhances the tail of the Rossby wave distribution rather than uniformly affecting all wave events. CMIP6 projections support this prediction by revealing a robust nonlinear response of upper-level waviness in the SSP585 scenario: extreme waves are amplifying at a rate up to 10 $m\ s^{-1}\ K^{-1}$ over extratropics, more than four times faster than the average wave activity response (about 2 $m\ s^{-1}\ K^{-1}$). The projected changes in extreme waves also scale linearly with projected increases in WCBs strength across models, including Aquaplanet simulations. Together, observations and model projections bridge the weather–climate schism surrounding future changes in midlatitude waviness by identifying WCBs as a key synoptic weather feature linking weather-scale diabatic forcing to long-term changes in upper-level Rossby wave statistics.

Our estimation about WCBs’ influence is overall consistent with previous studies on the broader diabatic effects on Rossby waves (*37, 38*). For example, in a case study of the 2021 Pacific Northwest heat wave event, the LWA reconstruction model estimates that the blocking amplitude would reduce by more than 50% after the diabatic forcing (estimated by LWA residual) is suppressed (*38*). Even for the regional climatological LWA amplitude, the diabatic contribution can still account for about 30% (*37*). All these studies support that diabatic heating may play an essential role in Rossby waves. However, these early diabatic estimations based on budget residual represent the broader nonconservative forcing, which may include many other components such as radiation, wave drags, friction, diffusion, etc. Our results here explicitly derive the diabatic contribution from WCB trajectories and extend the analysis to the full spectrum of wave events, hence establishing a more direct and robust linkage between Rossby waves and their upstream synoptic weather systems.

This WCB-driven mechanism is strongest in winter, when WCB activity reaches its seasonal maximum (*13*), which may partly explain why the amplification of summertime extreme upper-level waves is relatively weaker (Fig. S8). However, beyond WCB activity, other diabatic heating sources can also contribute to summertime amplification of extreme waves, such as mesoscale convective systems (*56*) and tropical cyclones, which are predicted to experience a poleward expansion and undergo more extratropical transitions under global warming (*57*). Quantifying the contribution of these diverse diabatic heating sources to upper-level wave amplification remains an important direction for future research.

The hemispheric asymmetry in the amplification of extreme upper-level waves could be affected by multiple factors. Arctic amplification, for example, has been suggested to weaken upper-level waviness in the Northern Hemisphere (NH), while having a more limited influence in the Southern Hemisphere (SH) (*53*). Additionally, our results suggest that hemispheric differences in future WCB changes may be another candidate, which could arise from the asymmetric cyclone or front responses between the two hemispheres, as WCBs are ultimately originated in surface extratropical cyclones.

Current CMIP6 models may not fully resolve the mesoscale structure associated with WCBs, such as embedded convection (*58*), which may to some extent influence the quantitative robustness of the proposed mechanism. Future work using high-resolution climate models that can better capture mesoscale WCB structures, rapid ascent, and diabatic processes will be important for further testing the proposed mechanism. In addition, upstream cyclones, WCBs and downstream Rossby waves are often closely coupled with each other, making it hard to study the casual relationship. A hierarchy of idealized model experiments could provide a more direct assessment of the role of moisture and WCB-related diabatic forcing in shaping extreme upper-level waves. For example, comparing extreme wave statistics between a dry dynamical-core simulation and a moist Aquaplanet configuration would help isolate how diabatic processes modify Rossby wave amplification under climate warming. Finally, understanding changes in other dynamical processes governing Rossby wave amplification remains equally important. However, disentangling these contributions such as the $\beta$ effect, baroclinic conversion, outflow divergence and downstream development may require a further separation of PV budget (*26*, *39*). Together, these efforts will clarify how moist and dry dynamical processes jointly shape future changes in upper-level Rossby waves.

# MATERIALS AND METHODS

## Reanalysis and climate model data

ERA5 6-hourly pressure-level reanalysis data during the satellite era (1979–2023) are used, including zonal wind (u), meridional wind (v), vertical velocity ($\omega$), and temperature (T). They will be further processed to track warm conveyor belts (WCBs), calculate potential vorticity (PV), local wave activity (LWA), and identify Rossby wave events (see later sections). In addition, daily output from 18 CMIP6 atmosphere–ocean general circulation models (AOGCMs), including u, v, $\omega$, and T, is analyzed to investigate projected climate changes by comparing the Historical simulations (1980–2000) with the SSP585 scenario (2080–2100). To enable a consistent multi-model comparison, all CMIP6 data are interpolated onto a common $1.5° \times 1.5°$ horizontal grid and 12 pressure levels (1000, 925, 850, 700, 500, 300, 250, 200, 150, 100, 50, and 10 hPa). Model information is summarized in Table S1.

## Tracking of Warm Conveyor Belts (WCBs)

Warm conveyor belts (WCBs) are identified using a Lagrangian trajectory-based approach following previous studies (*13*, *36*). For ERA5, 48-hour forward trajectories are initialized every 6 hours using pressure-level data spanning 1979–2023. Trajectories are released from a global grid with approximately 80-km horizontal spacing. Vertically, air parcels are initialized every 20 hPa in the lower troposphere between 1000 and 700 hPa. Grid points below the surface (i.e., where pressure exceeds surface pressure) are excluded. Kinematic trajectories are calculated using the three-dimensional wind fields (u, v, and vertical velocity $\omega$). Parcel positions are updated iteratively with a temporal resolution of 30 minutes, with winds linearly interpolated in both space and time between the available data fields. At each time step, horizontal advection is computed from u and v, while vertical displacement is derived from $\omega$, ensuring a continuous representation of parcel motion along the trajectory. Potential WCBs are then defined as trajectories that ascend by at least 600 hPa within 48 hours.

For most CMIP6 model outputs, only daily mean fields are available. As a result, vertical motions ($\omega$) are substantially weaker than those in ERA5 instantaneous hourly data, leading to an underestimation of WCB strength. Applying the conventional 600-hPa ascent criterion therefore becomes overly restrictive, resulting in WCB frequencies nearly one order of magnitude lower than those in observations. To account for this difference, we relax the ascent criterion to 400 hPa while additionally requiring each WCB trajectory to reach at least the 325 K isentropic level, ensuring that the identified trajectories represent deep ascending airstreams capable of influencing upper-tropospheric circulation. Notably, among the 18 AOGCMs of CMIP6, BCC-CSM2-MR, KACE-1-0-G and IITM-ESM models do not provide available vertical velocity data (see Table S1) and therefore are not included in WCB related analysis such as Figure 3c and Figure S10.

## Local wave activity

Upper-level Rossby wave is quantified by the local finite-amplitude wave activity (LWA) on the isentropic surface (*59*, *60*). LWA measures the deviation of PV contours from their wave-free reference state, which quantifies the jet stream waviness on a local scale. The calculation of LWA follows the equation below:

$$A(\phi_e, \lambda, \theta, t) = \frac{a}{cos\phi_e} \left( \int_{q_e \geq 0, \phi \leq \phi_e, \lambda = const} q_e \sigma cos\phi d\phi - \int_{q_e \leq 0, \phi \geq \phi_e, \lambda = const} q_e \sigma cos\phi d\phi \right) \quad \text{(S1)}$$

where $a$ is the earth radius, $\phi$, $\lambda$ represent the latitude and longitude respectively, $q$ is the Ertel PV $q = -g\eta\nabla_p\theta$ , $\eta$ is the absolute vorticity and $\theta$ is the potential temperature, $\sigma$ is the isentropic density $\sigma = -\frac{1}{g}\frac{\partial p}{\partial \theta}$, $q_e = q - Q(\phi_e)$ is the deviation from the reference state $Q(\phi_e)$ at its equivalent latitude $\phi_e$. The relation between $Q(\phi_e)$ and $\phi_e$ is connected by the same bounded air mass $\iint_{q \geq Q} \sigma dS = \iint_{\phi \geq \Phi} \sigma dS$.

LWA retains strong phase information of a Rossby wave, allowing individual ridges and troughs to be clearly distinguished. However, an extreme Rossby wave sometime manifests itself as a combined packet, comprising a sequence of ridges or troughs embedded within the same envelope, commonly known as Rossby wave packet. Therefore, to better capture coherent extreme Rossby wave events, we smooth the LWA through convolution with a Hann window based on the diagnosed local wavenumber (*59*). This filtering reduces the influence of individual wave phases and instead highlights the broader, coherent envelope of Rossby wave activity. Note, the LWA presented in this manuscript always refers to the filtered LWA.

## Identification of coherent Rossby wave events

Coherent upper-level wave events are identified according to the spatial and temporal continuity of the filtered local wave activity (LWA, see the above session) on the isentropic surface (e.g. 325 K). First, anomalous LWA patches are detected at each time step (6-hourly for ERA5 and daily for CMIP6) by applying an amplitude threshold. This threshold is defined as the median of the meridional maximum LWA over the full analysis period.

Second, LWA patches are linked in time to form coherent events based on their spatial continuity. Two consecutive LWA patches are considered part of the same event if the displacement of their centers (defined by the maximum LWA) is less than 1000 km for ERA5 (6-hourly) and 4000 km for CMIP6 (daily), reflecting differences in temporal resolution.

Finally, only events whose LWA patch exceeds 15° in longitudinal extent at the time of peak amplitude are retained for analysis. This criterion ensures that all detected Rossby wave events are larger than one Rossby deformation radius to avoid mesoscale or small-scale features.

**Reconstruction of Rossby wave events**

To quantify the role of warm conveyor belts (WCBs) in amplifying upper-level Rossby waves, we perform a targeted perturbation experiment in which each wave event is reconstructed both with and without WCB forcing. The difference between these two reconstructions provides a direct estimate of the contribution of WCBs to Rossby wave amplification.

The lifecycle of upper-level Rossby waves can be described by the evolution of potential vorticity (PV) on the isentropic level (e.g. 325 K), governed by Eq. (S2). In this framework, the full PV tendency is decomposed into horizontal PV advection (representing dry dynamical processes), diabatic PV forcing induced by WCBs, and residual forcing representing all remaining diabatic processes. A sixth-order hyperdiffusion term is included to ensure numerical stability.

$$\frac{\partial Q}{\partial t} = \underbrace{-U\frac{\partial Q}{\partial x} - V\frac{\partial Q}{\partial y}}_{horizontal\ advection} \underbrace{-\dot{\theta}\frac{\partial Q}{\partial \theta}_{WCB} + \frac{DQ}{Dt}_{WCB}}_{PV\ tendency\ due\ to\ WCB} + \underbrace{Res}_{other\ diabatic\ processes} + \nu\nabla^6 Q \tag{S2}$$

For each identified wave event, we first integrate Eq. (S2) forward in time for three days prior to the wave peak. This integration serves as the control reconstruction with all forcing terms included to reproduce the observed wave event (see Fig. S2 for this validation). The model is integrated using a 10-minute time step, with the initial condition taken from the observed PV field three days prior to the peak. Background winds (u, v) are diagnosed from ERA5 and linearly interpolated in time to match the integration step. Note that, this treatment assumes the background winds do not change substantially during the 3-day model integration, which is reasonable because PV inversion suggests that changes in u and v are on the order of ~1m/s/day, smaller than the background winds on the order of ~10m/s.

The PV tendency associated with WCBs includes two parts: vertical PV transport by WCBs ($-\dot{\theta}\frac{\partial Q}{\partial \theta}_{WCB}$) and WCBs-induced diabatic PV generation ($\frac{DQ}{Dt}_{WCB}$). The WCBs induced diabatic PV generation is diagnosed using Lagrangian trajectories (see Tracking WCBs) by identifying parcels that cross the target isentropic surface (e.g., 325 K). For each crossing, the diabatic PV tendency is estimated as a finite difference, $[PV(t+\Delta t)-PV(t)]/\Delta t$, with $\Delta t$ =30 minutes (since 30 mins corresponding to the temporal resolution of the WCB trajectory calculations). Similarly, for the vertical PV transport, the diabatic heating term $\dot{\theta}$ is diagnosed by $[\theta(t+\Delta t)-\theta(t)]/\Delta t$ for each WCB parcel that is crossing the selected isentrope. $\frac{\partial Q}{\partial \theta}$ is then calculated based on central difference between upper and lower isentropic level. After collecting all these terms associated with the crossing WCB trajectories within each 6 hourly interval, these irregularly distributed PV tendencies are then mapped onto a regular $1° \times 1°$ grid using inverse-distance-weighted interpolation and then linearly interpolated in time to the 10-minute integration time steps for iteration.

Figure. S4 illustrates an example control reconstruction for an extreme wave event on $22^{nd}$ September 1993, which subsequently led to severe flooding over western Europe. The close agreement between the observed evolution (first row) and the control reconstruction with full forcing terms (second row) demonstrates that the simplified model successfully captures the essential dynamics governing the Rossby wave lifecycle.

$$\frac{\partial Q_{mod}}{\partial t} = -U\frac{\partial Q_{mod}}{\partial x} - V\frac{\partial Q_{mod}}{\partial y} + 0 + Res + \nu\nabla^6 Q_{mod} \tag{S3}$$

To isolate the contribution of WCBs, we perform a second integration in which all the negative PV tendencies associated with WCBs are removed, namely the counterfactual WCB-removal experiment, while the background winds and the residual term are kept unchanged (Eq. (S3)). Positive PV tendencies along with some WCB trajectories are retained and are absorbed in the residual term, as they likely reflect diabatic processes unrelated to latent heating or include errors due to tracking algorithm. The modified system is then integrated forward in time using the same numerical configuration as in the control run. The resulting PV pattern and wave activity after the three-day integration represent a hypothetical state of this wave event in which WCB-induced diabatic forcing is absent. Differences in local wave activity and PV between the control and WCB-removal integrations therefore provide a quantitative measure of the contribution of WCBs to the amplification of upper-level Rossby waves. The third row in Fig. S4 illustrates this hypothetical state of the selected extreme wave event. Without WCB forcing, the wave packet propagates downstream but fails to grow into an extreme event, with its maximum local wave activity reduced by more than 50%. The results may be sensitive to the methodology choice in the counterfactual experiments. A sensitivity check regarding (1) different WCB ascending thresholds and (2) treatment for positive PV tendencies is performed and discussed in the later section and Fig. S6.

We also perform another two additional complementary experiments: (1) retaining WCB forcings while removing the eddy PV advection terms ($-u'\frac{\partial Q}{\partial x} - v'\frac{\partial Q}{\partial y}$); and (2) removing the residual terms while keeping all other terms. The first experiment is designed to test the role of dry processes such as the $\beta$ effect, baroclinic conversion, and downstream development, which are collectively represented by the eddy PV advection, in Rossby wave development (Fig. S3, S5). The second experiment tests the role of residual forcing, which may primarily arise from the PV diffusion and is therefore expected to exert a damping effect (Fig. S5).

## Validation of the reconstruction model

Figure S2 compares the maximum LWA of all observed wave events from ERA5 with their corresponding control reconstructions using the full PV forcing. The strong agreement between reconstructed and observed LWA ($R^2 = 0.95$; RMSE = 21.8 $ms^{-1}$) demonstrates that the control reconstruction reliably reproduces the amplitude of observed Rossby wave events. This agreement therefore provides confidence that differences in LWA between the control and WCB-removal experiments can be used to quantify the contribution of WCB-related forcing to upper-level Rossby wave amplification.

## Sensitivity checks of the WCB-removal experiments

To test the sensitivity of the estimated WCB contribution to methodological choices in the counterfactual experiment, four additional experiments are performed varying both the pressure-ascent threshold used to identify WCB trajectories and whether only negative or all WCB-associated PV tendencies are removed.

As shown in the Figure S6, relaxing the WCB ascent threshold to 500 hPa increases the estimated contribution to extreme Rossby waves. For example, when only negative PV forcing is removed, the LWA contribution increases from approximately 30% under the 600-hPa threshold to ~40% under the 500-hPa threshold. This occurs because the relaxed ascent criterion identifies more air parcels as WCBs, increasing their spatial coverage and the associated diagnosed PV forcing. In contrast, the 700-hPa threshold appears overly restrictive: only a small number of air parcels are identified as WCBs, and the resulting LWA contribution becomes very small.

In addition, how to deal with the positive PV forcings from WCBs in the counterfactual experiments may also influence the results. Under the default 600hPa WCB threshold, removing all PV forcings from WCBs (including both negative and positive PV tendencies) can reduce the average LWA contribution from 30% to ~18%. Relaxing the WCB threshold to 500hPa will make this number to ~23%.

In the upper troposphere, the canonical WCB-related PV response is dominated by negative PV tendencies due to the vertical structure of latent heating, which typically increases with height through the lower to middle troposphere and decreases with height aloft. Positive PV forcings along WCBs are not expected in the upper troposphere, which may come from (1) other diabatic processes, (2) different stages of WCB trajectories or (3) errors in the tracking algorithm. We therefore focus our counterfactual experiment on removing only the negative WCB-associated PV tendencies that are most directly linked to upper-level WCB outflows and related moist processes. Importantly, removing all WCB-associated PV tendencies reduces the overall magnitude of the diagnosed WCB contribution but does not alter our central conclusion: the WCB contribution remains strongly dependent on wave amplitude, with a small influence on weak-to-moderate waves and a rapidly increasing influence toward the extreme tail of the Rossby wave distribution.

## Acknowledgments

**Funding:**

National Oceanic and Atmospheric Administration grant NA24OARX431C0054-T1-01 (LW)

National Aeronautics and Space Administration grant 80NSSC24K0036 (ZL, LW)

**Author contributions:**

Conceptualization: ZL, LW

Methodology: ZL, LW, TAS

Investigation: ZL, LW, TAS

Visualization: ZL, LW

Funding acquisition: LW

Project administration: LW

Supervision: LW

Writing – original draft: ZL, LW

Writing – review & editing: ZL, LW, TAS

**Competing interests:** Authors declare that they have no competing interests.

**Data, code, and materials availability:** The ECMWF ERA5 reanalysis is available at (https://ecmwf.int/en/forecasts/datasets/reanalysis-datasets/era5). The CMIP6 outputs are available at (https://esgf-node.llnl.gov/projects/cmip6/). The code for calculating local wave activity at isentropic level is referring to (https://github.com/paologhinassi/RWPtools, ref (*59*)). Other codes are available at (https://zenodo.org/records/23065843, ref (*61*)).

## Supplementary Materials

Table S1

Figs. S1 to S10

# Supplementary Materials for

## Strengthened Warm Conveyor Belts Amplify Upper-level Rossby Wave Extremes in a Warming Climate

Zhaoyu Liu* *et al.*

*Corresponding author. Email: liu3315@purdue.edu; leiwang@purdue.edu

**This PDF file includes:**

Figs. S1 to S10
Table. S1

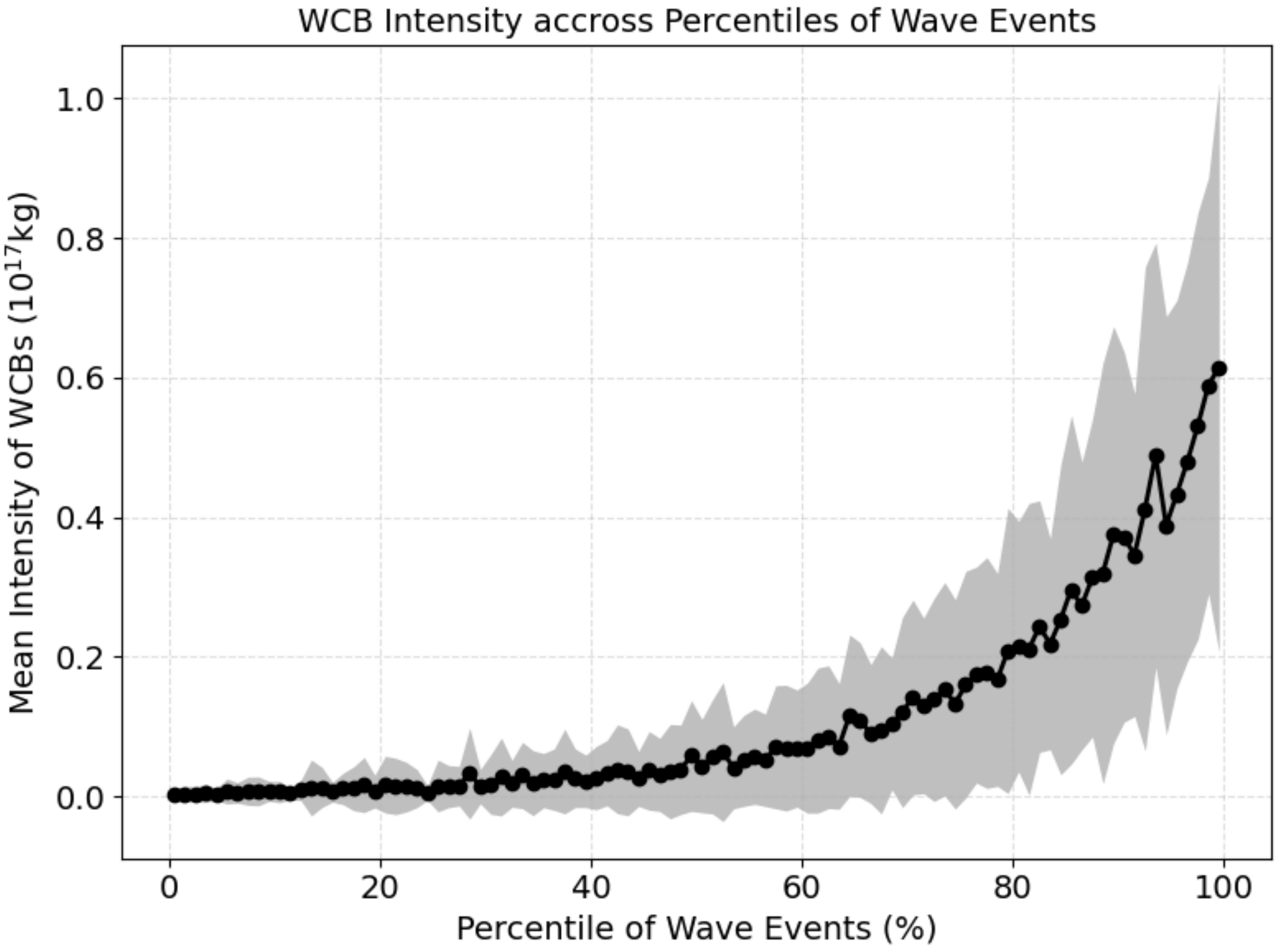

**Fig. S1. Nonlinear relationship between Rossby wave amplitude and warm conveyor belt (WCB) strength.** Wintertime upper-level Rossby wave events in both hemispheres are ranked by wave amplitude and grouped into percentile bins. The solid curve shows the mean WCB strength associated with each wave percentile, while the grey shading denotes ±1 standard deviation of WCB strength within each percentile bin.

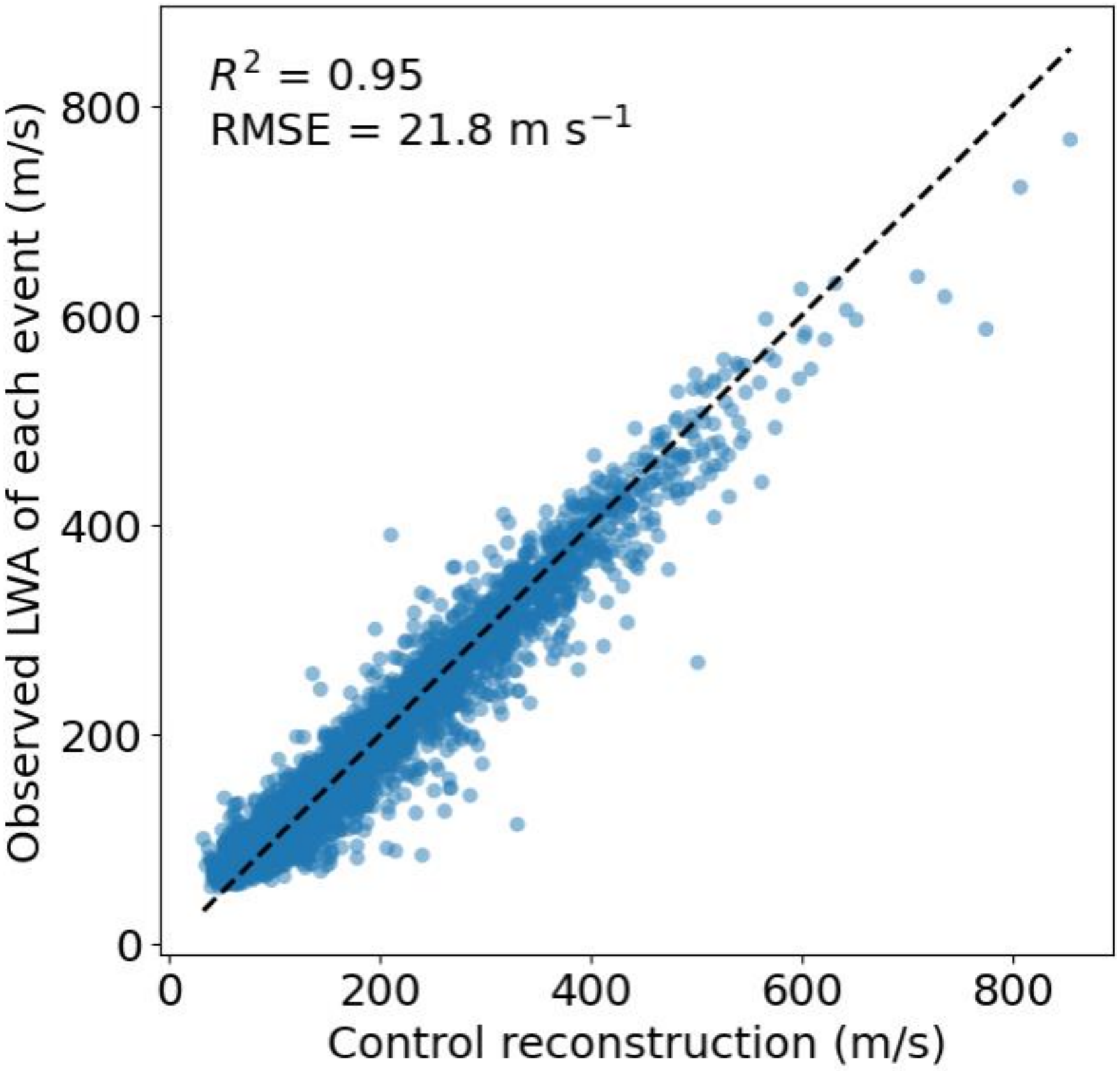

**Fig S2. Validation of the control reconstruction against observed Rossby wave events.** Scatter plot comparing the maximum local wave activity (LWA) of each Rossby wave event observed in ERA5 (y axis), with that obtained from the corresponding control reconstruction using the full PV forcing (x axis). The strong agreement between reconstructed and observed LWA ($R^2 = 0.95$; RMSE = 21.8 $ms^{-1}$) demonstrates that the control reconstruction reliably reproduces the amplitude of observed Rossby wave events.

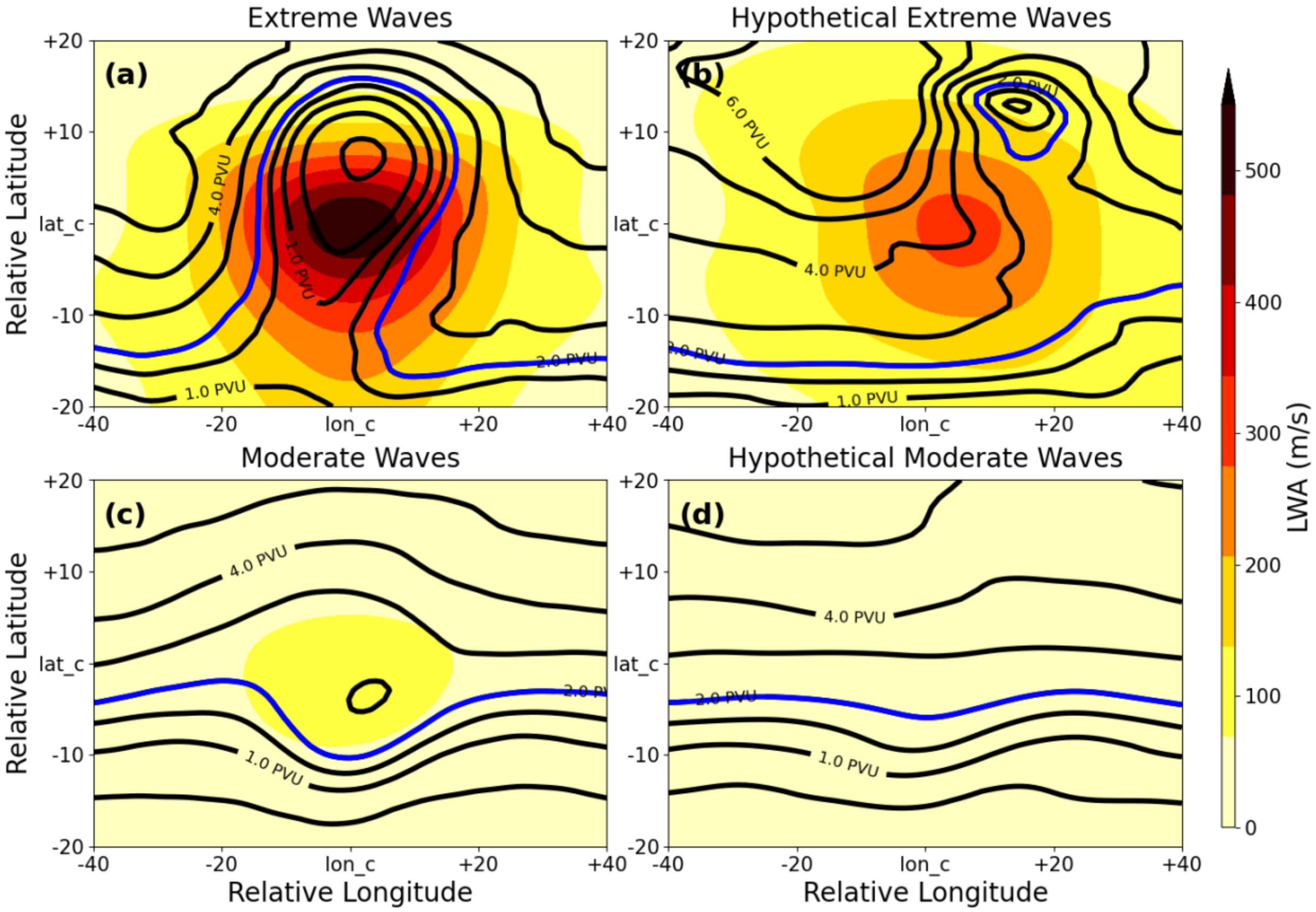

**Fig. S3. Reconstruction of upper-level wave events with and without dry dynamical processes.** Reconstruction of (a,b) extreme ($>99^{th}$) and (c,d) moderate ($\sim 50^{th}$) upper-level wave events on the 325-K isentropic surface during Northern Hemisphere extended winter (NDJFM). Panels (a,c) show the composite potential vorticity (PV; contours) and corresponding local wave activity (LWA; shading) on the peaking dates of upper-level wave events, reconstructed with the full PV forcings. Panels (b,d) show the corresponding reconstruction with dry dynamical processes ($-u' \frac{\partial Q}{\partial x} - v' \frac{\partial Q}{\partial y}$) being removed. The marked blue contour indicates the 2PVU dynamical tropopause.

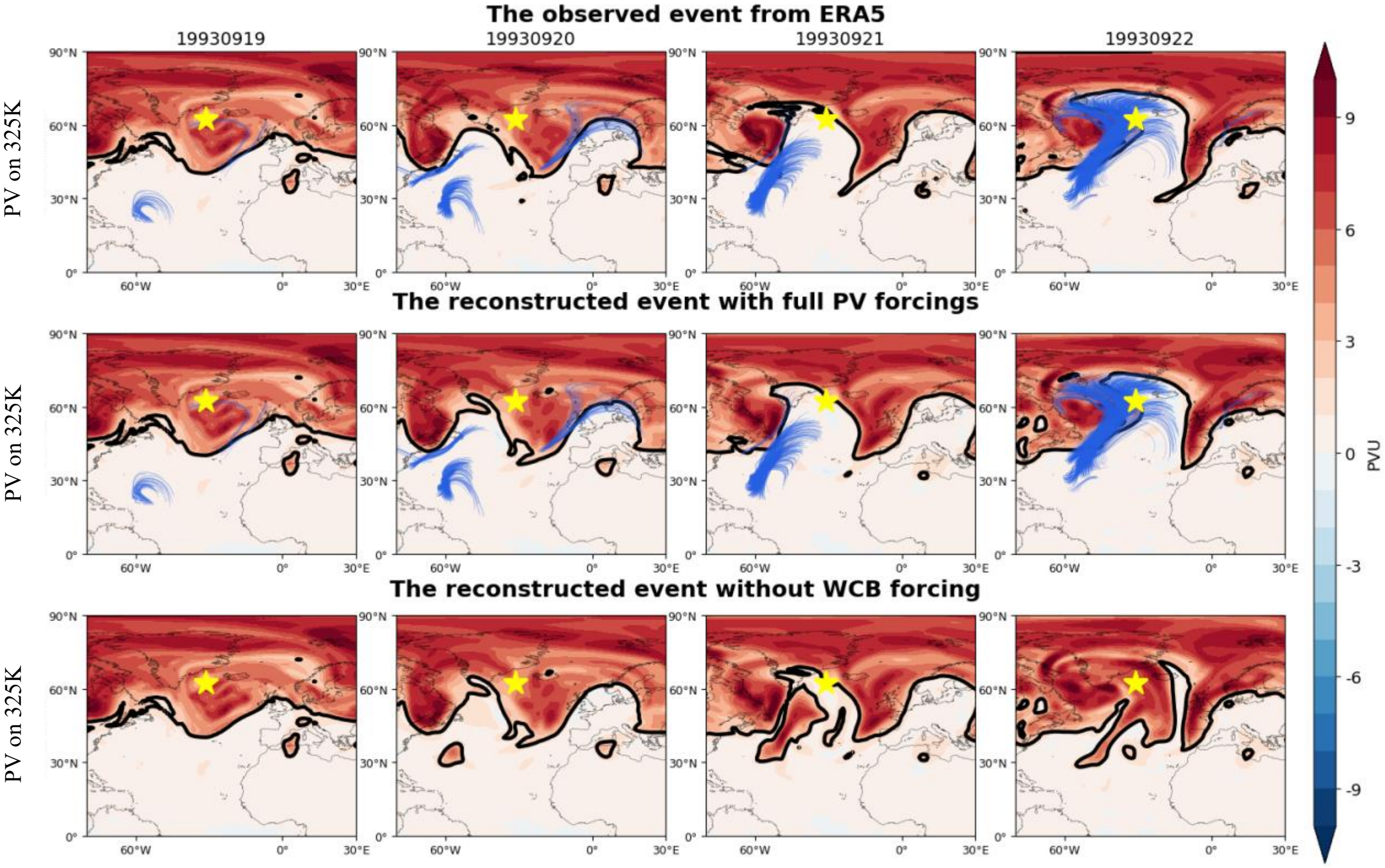

**Fig. S4. Example of extreme upper-level wave event reconstruction.** Reconstruction of one extreme upper-level (325K) wave event on September 22nd 1993, which subsequently led to severe flooding over western Europe. Shading shows potential vorticity (PV) on the 325K isentrope, ranging from -10 to 10 PVU ($1 \times 10^{-6}\ Km^2kg^{-1}s^{-1}$), with 1PVU as the interval. Black line is the characteristic 2PVU contour (dynamic tropopause). The yellow star marks the center location of this wave event, where local wave activity reaches the maximum. Blue trajectories indicate warm conveyor belt (WCB) air parcels initialized 48 hours prior to each panel date. The first row shows the observed 3-day evolution of this wave event from ERA5. The second row shows the corresponding 3-day reconstruction with full PV forcings as the control simulation. The third row shows the corresponding 3-day reconstruction without WCB-induced PV forcing.

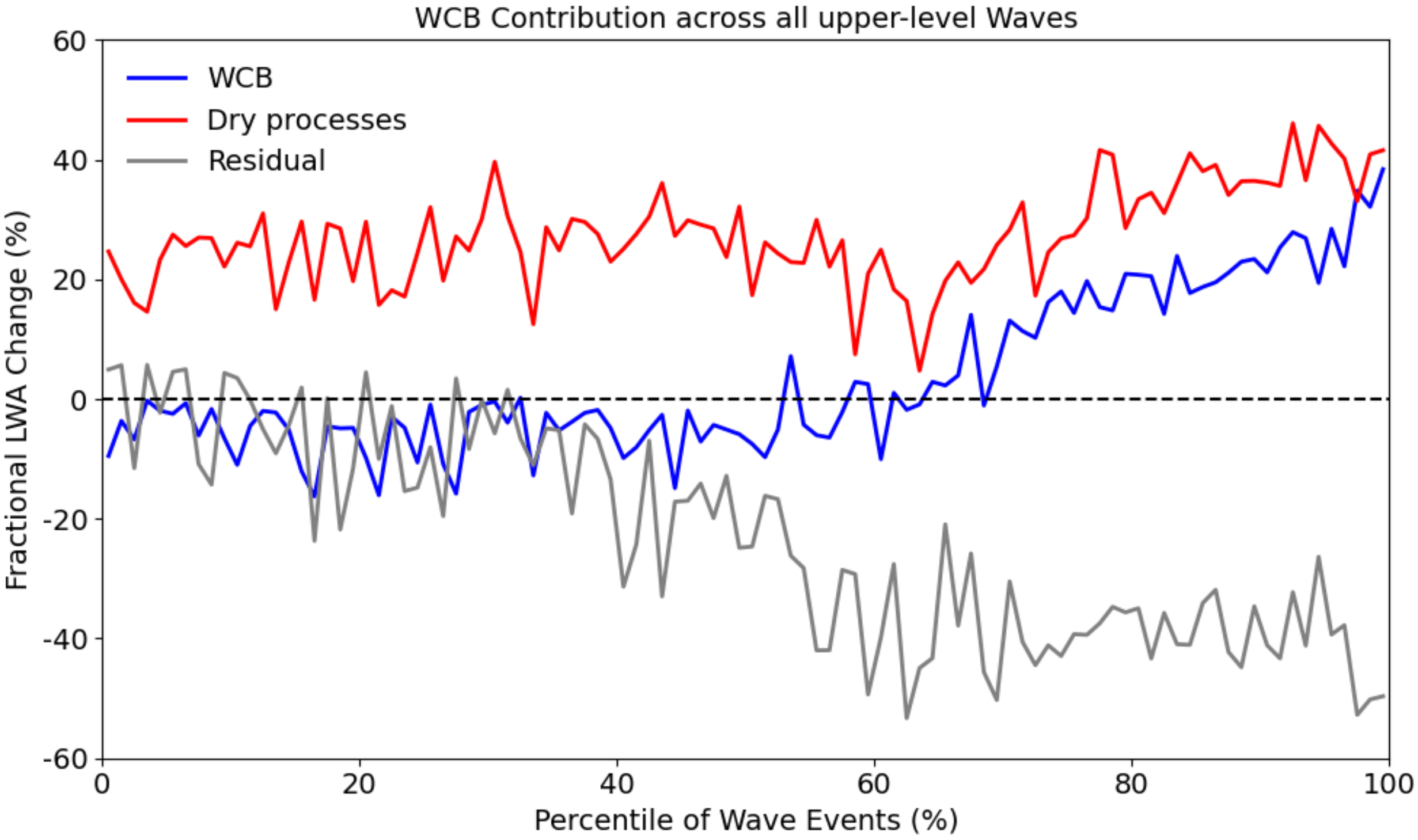

**Fig. S5. Contribution of different processes across all upper-level wave events.** Fractional changes in LWA contributed by WCBs (blue), dry processes (red) and residual forcings (grey) across different percentiles of wave events from $1^{st}$ to $99^{th}$. The fractional change is an average of all wave events within that percentile bin.

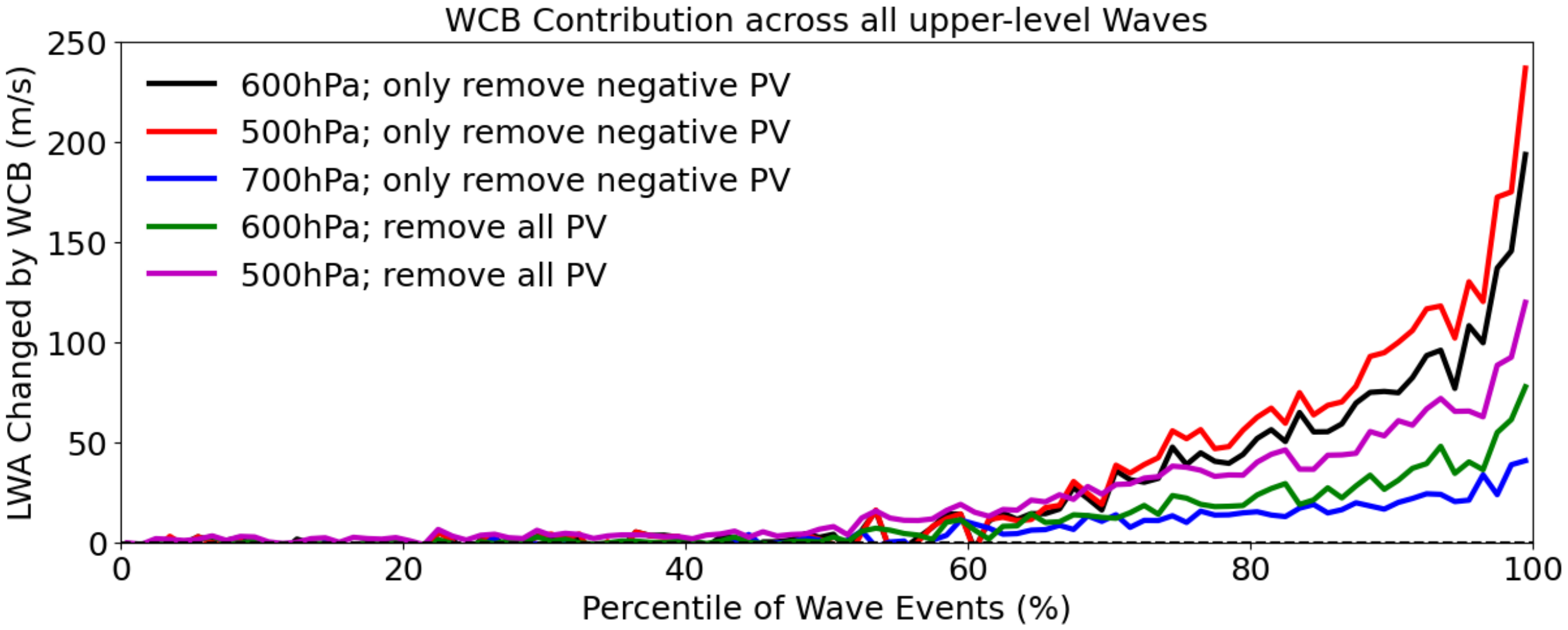

**Fig. S6. Sensitivity check of the WCB removal experiments.** WCB-induced LWA changes across the distribution of upper-level Rossby wave events, evaluated using different WCB ascent thresholds (500, 600, and 700 hPa within 2 days), and PV-removal criteria (remove only negative WCB-associated PV tendencies or remove all WCB-associated PV tendencies).

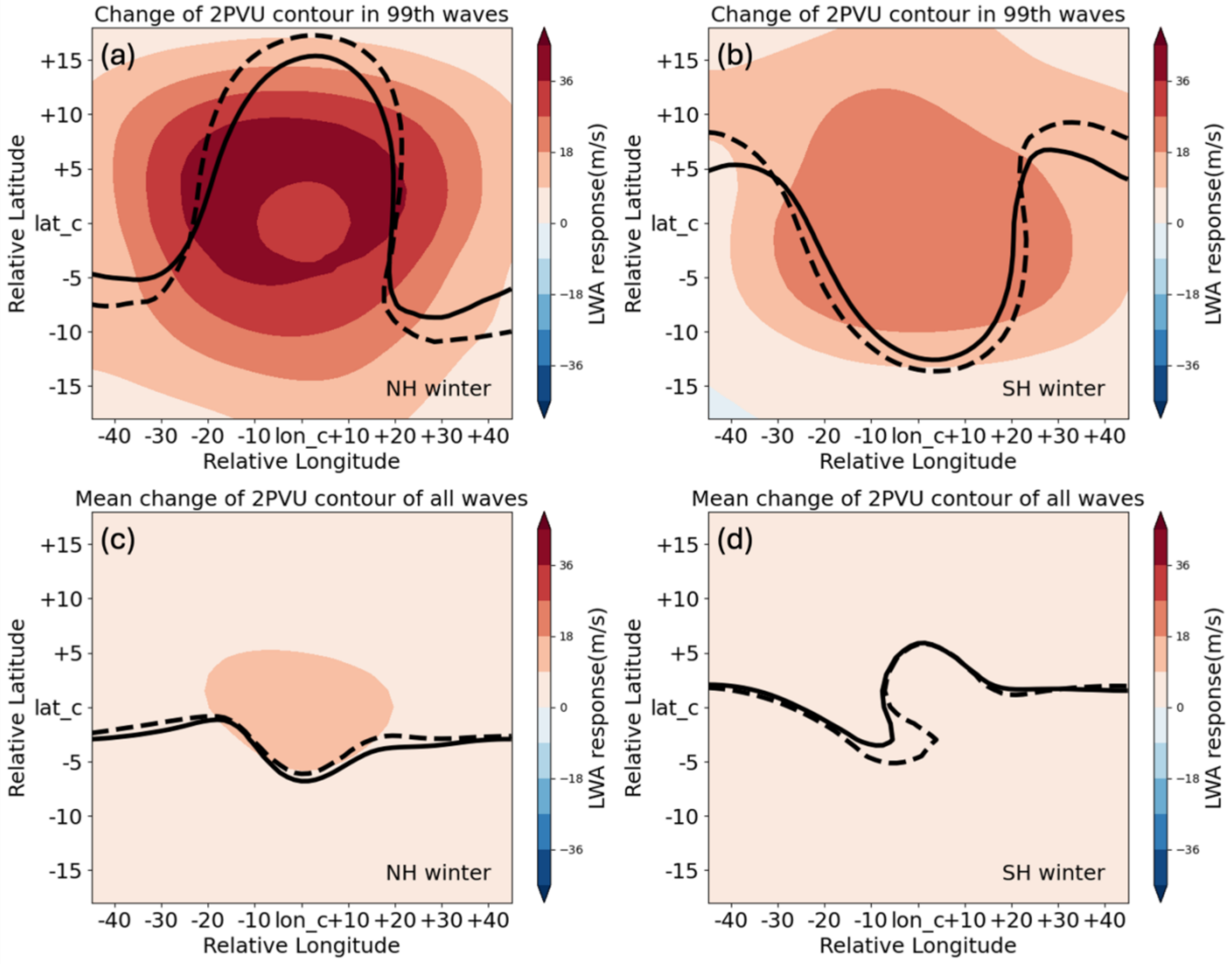

**Fig. S7. Changes in PV meandering of upper-level waves.** (a) 2PVU contour composited for all identified extreme upper-level wave events in Northern Hemisphere winter (DJF) in Historical runs (solid) and SSP585 runs (dashed), shading represents the corresponding change of local wave activity of those extreme wave events. (b) Same as (a) but for Southern Hemisphere winter (JJA). (c) 2PVU contour composited for all upper-level wave events in Northern Hemisphere winter (DJF). (d) Same as (c) but for Southern Hemisphere winter (JJA).

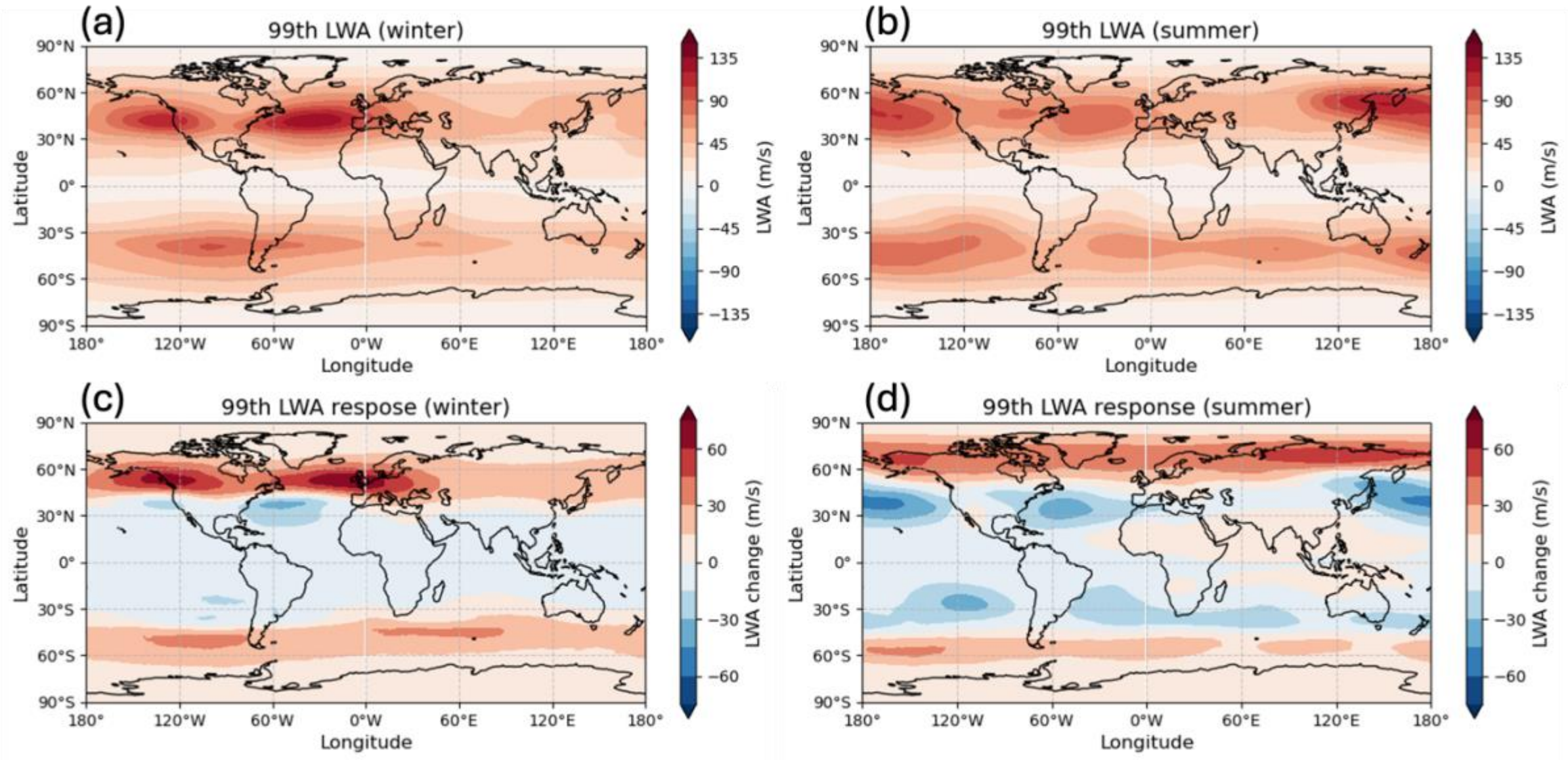

**Fig. S8. Spatial pattern of extreme ($99^{th}$) LWA and its future response.** $99^{th}$ upper-level (325K) LWA in historical run in (a) winter, (b) summer. Changes (SSP585 minus historical) of $99^{th}$ upper-level LWA in (c) winter and (d) summer.

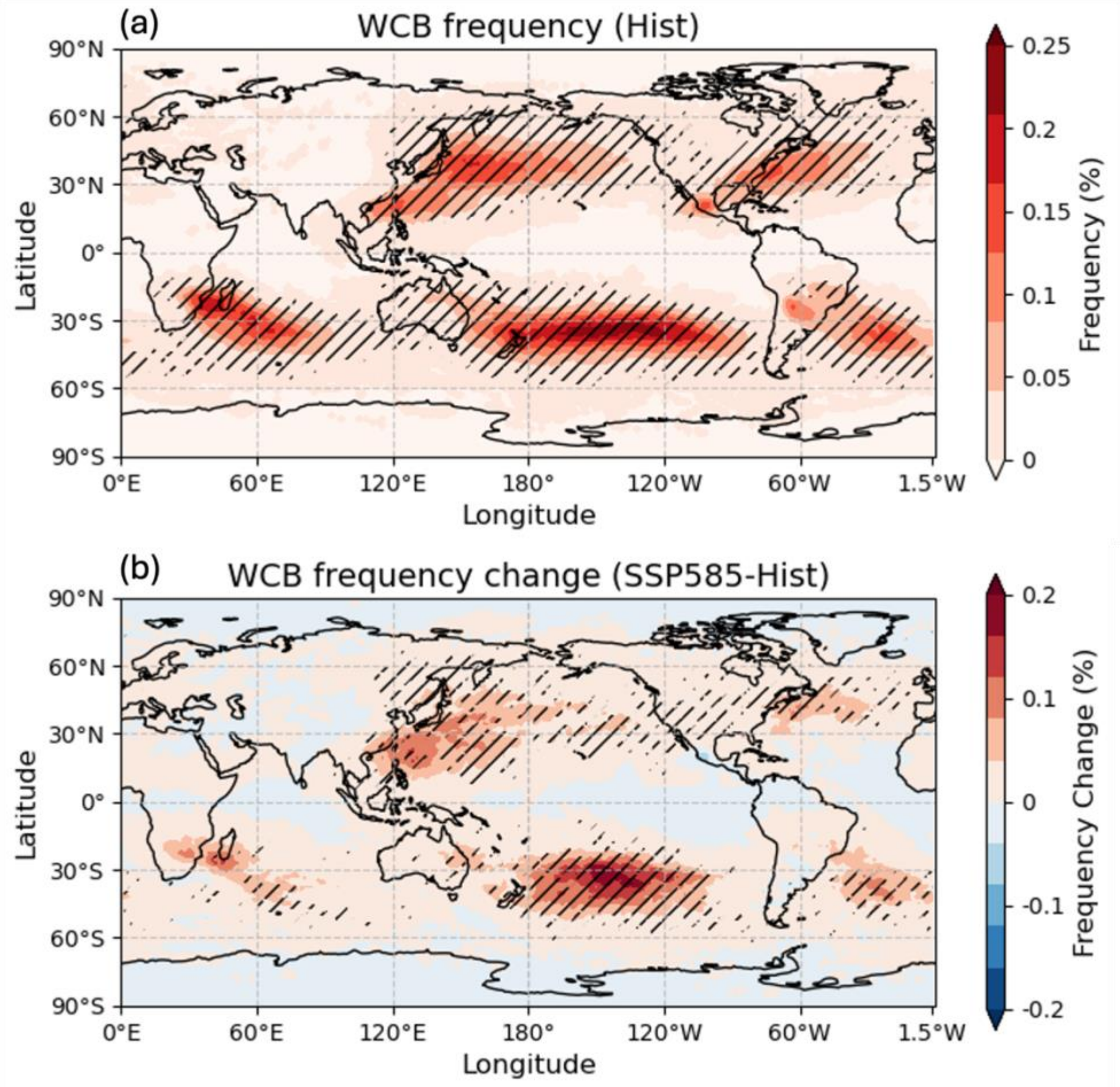

**Fig. S9. Changes in WCB occurrence frequency under global warming:** (a) Multi-model mean warm conveyor belt occurrence frequency in historical runs. Shading indicates the percentage of days during which at least one WCB trajectory is located in a ±0.75° box around the considered grid point, 48h after the start of the ascent. Hatching indicates regions where the multi-model mean is significant at the 95% confidence. (b) Projected change of warm conveyor belt occurrence frequency (SSP585 minus historical).

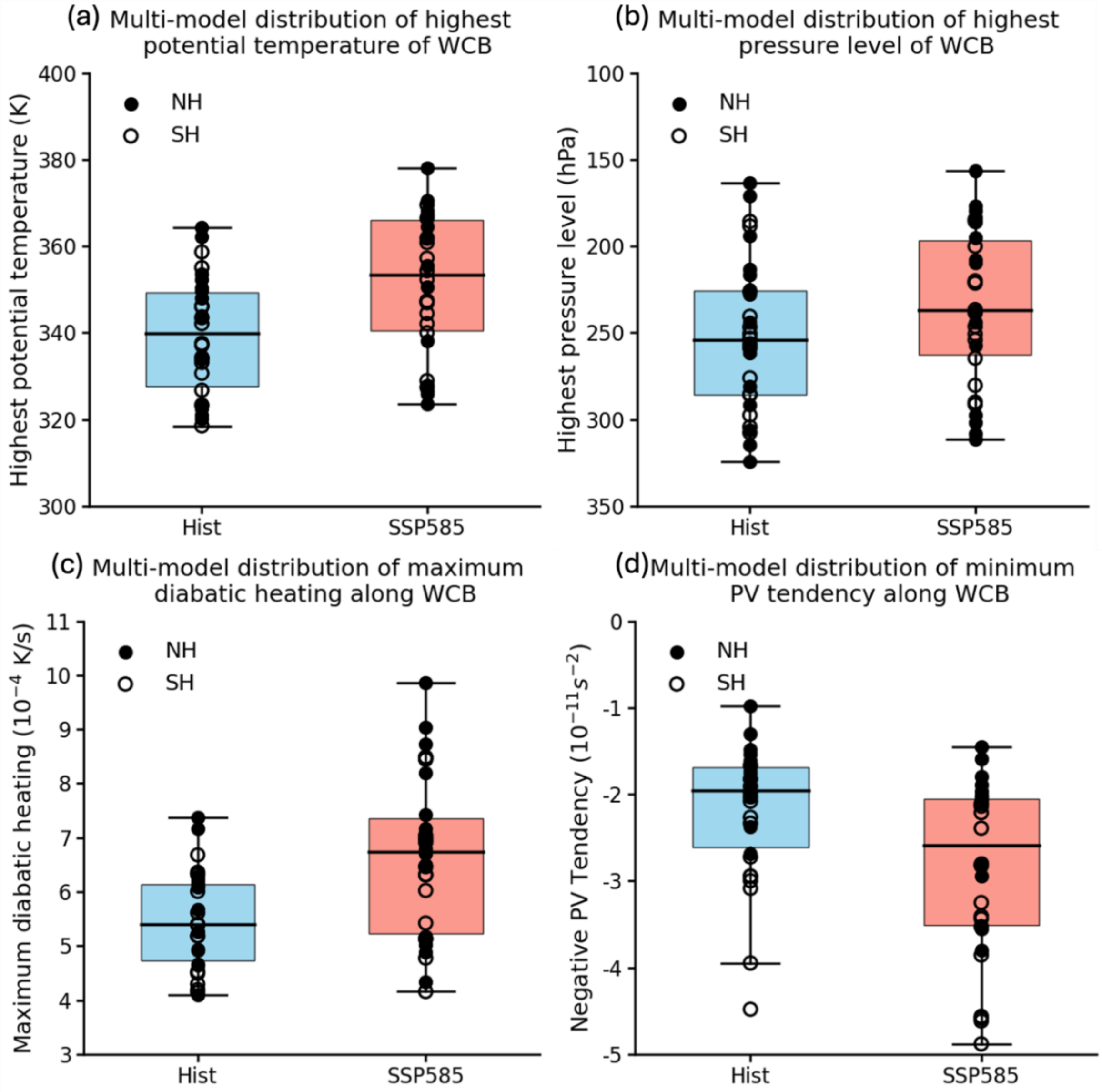

**Fig. S10. Changes in WCB properties under global warming:** Boxplots show the multi-model distribution of key WCB characteristics across 15 CMIP6 models for the historical climate (blue) and SSP585 scenario (red). Shown are (a) maximum potential temperature reached by WCB trajectories, (b) minimum pressure level reached (hPa), (c) maximum diabatic heating rate along WCB trajectories, and (d) minimum potential vorticity (PV) tendency along WCB trajectories. Boxes indicate the interquartile range, with the central line marking the median and whiskers extending to 1.5 times the interquartile range. Solid (open) circles denote individual Northern Hemisphere (Southern Hemisphere) models.

**Table. S1.**
CMIP6 models analyzed in this study.

| *Model* | *Realization* | *Variables* | *Scenario* |
| --- | --- | --- | --- |
| ACCESS-CM2 | r1i1p1f1 | u, v, T, ω | historical, SSP5-8.5 |
| BCC-CSM2-MR | r1i1p1f1 | u, v, T | historical, SSP5-8.5 |
| CanESM5 | r1i1p1f1 | u, v, T, ω | historical, SSP5-8.5 |
| CESM2-WACCM | r1i1p1f1 | u, v, T, ω | historical, SSP5-8.5, aqua, aqua-p4K |
| FGOALS-g3 | r1i1p1f1 | u, v, T, ω | historical, SSP5-8.5 |
| GFDL-CM4 | r1i1p1f1 | u, v, T, ω | historical, SSP5-8.5 |
| IITM-ESM | r1i1p1f1 | u, v, T, | historical, SSP5-8.5 |
| INM-CM4-8 | r1i1p1f1 | u, v, T, ω | historical, SSP5-8.5 |
| INM-CM5-0 | r1i1p1f1 | u, v, T, ω | historical, SSP5-8.5 |
| IPSL-CM6A-LR | r1i1p1f1 | u, v, T, ω | historical, SSP5-8.5, aqua, aqua-p4K |
| KACE-1-0-G | r1i1p1f1 | u, v, T | historical, SSP5-8.5 |
| MIROC6 | r1i1p1f1 | u, v, T, ω | historical, SSP5-8.5, aqua, aqua-p4K |
| MPI-ESM1-2-HR | r1i1p1f1 | u, v, T, ω | historical, SSP5-8.5 |
| MPI-ESM1-2-LR | r1i1p1f1 | u, v, T, ω | historical, SSP5-8.5 |
| MRI-ESM2-0 | r1i1p1f1 | u, v, T, ω | historical, SSP5-8.5, aqua, aqua-p4K |
| NorESM2-LM | r1i1p1f1 | u, v, T, ω | historical, SSP5-8.5 |
| NorESM2-MM | r1i1p1f1 | u, v, T, ω | historical, SSP5-8.5 |
| TaiESM1 | r1i1p1f1 | u, v, T, ω | historical, SSP5-8.5, aqua, aqua-p4K |